\documentclass[aip,apl,reprint,amsmath,floatfix]{revtex4-2}
\usepackage{graphicx}
\usepackage[T1]{fontenc}
\usepackage{newtxtext,newtxmath}
\usepackage{bm}
\usepackage{microtype}
\usepackage{hyperref}
\hypersetup{hidelinks,pdftitle={Control of Dirac electron beam width by a triangular magnetic insulator},pdfauthor={Can Yesilyurt}}
\newcommand{\um}{\ensuremath{\mu\mathrm{m}}}
\newcommand{\bz}{\ensuremath{B_z}}
\providecommand{\degangle}{^{\circ}}
\begin{document}
\title{Control of Dirac electron beam width by a triangular magnetic insulator}
\author{Can Yesilyurt}
\email{cyesil@nanorescenter.com}
\affiliation{Nanoelectronics Research Center, Istanbul, Turkey}

\begin{abstract}
Reversing the remanent magnetization of a triangular magnetic insulator switches a Dirac electron beam between narrowing and broadening at zero applied field. Micromagnetic relaxation leaves the mean magnetization nearly parallel to the hypotenuse, but local rotation near the base causes the transverse impulse to change sign across the beam. In time-dependent Dirac simulations, the ratio of the larger to the smaller rms beam width at a fixed detector increases from 1.36 to 2.10 as the carrier energy decreases. A uniformly magnetized triangle shifts the centroid farther but changes the width only slightly upon reversal. For small deflections, a spatial moment of the stray field predicts that the difference in beam variances scales inversely with carrier energy.
\end{abstract}
\maketitle
\setlength{\textfloatsep}{12pt plus 2pt minus 2pt}
\setlength{\dbltextfloatsep}{12pt plus 2pt minus 2pt}

For a rectangular ferromagnetic layer with in-plane magnetization along the transport axis, the perpendicular fringe fields at the two edges deflect electrons in opposite directions. In our earlier work on Weyl semimetals, we used this geometry to modulate conductance\cite{siu17} and achieve electrically tunable valley polarization.\cite{sr19} Both studies considered finite-width fringe fields as well as the $\delta$-function approximation. In this one-dimensional model, an electron can recover its initial direction yet remain laterally displaced.

Proposed spin and valley filters in silicene combine strain, exchange, and fringe fields\cite{apex15} or use a perpendicular electric field to tune a ferromagnetic barrier.\cite{sood14} Fringe fields from ferromagnetic stripes enable valley filtering in strained graphene.\cite{fujita10,adv16} A perpendicular magnetic field can suppress normal-incidence Klein tunneling at a monolayer graphene $p$--$n$ junction.\cite{bala13} In Weyl semimetals, localized fields modify Klein tunneling\cite{sr16} and group delay.\cite{xu18} Magnetic barriers can refract Dirac electrons\cite{ghosh} and collimate them along a channel edge.\cite{cerchez} Magnetic focusing\cite{tay} and directional injection\cite{liu} probe ballistic transport in graphene.

Electrostatic barriers can shift the angle of perfect transmission in tilted Weyl cones\cite{apl17} and produce direction-dependent transmission in a triangular geometry.\cite{can} Here we replace the triangular gate with a magnetic insulator whose edge separation varies across the beam. In equilateral Permalloy triangles, Lara \textit{et al.}\cite{lara} observed a buckle state at zero field after saturation parallel to the base. For our right triangle, we calculate the remanent states after applying opposite fields along the hypotenuse and show how reversal controls the beam width.

\begin{figure}[t]
\includegraphics[width=\columnwidth]{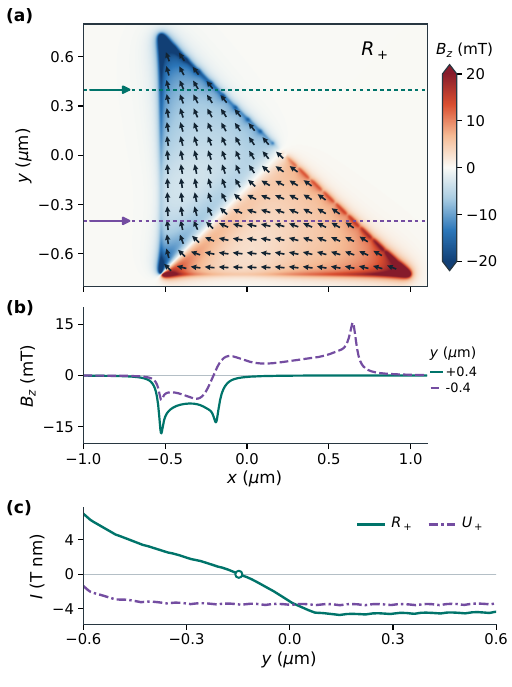}
\caption{\label{f:field}(a) Thickness-averaged in-plane magnetization at remanence (arrows) and $B_z$ at the carrier plane (color). (b) Field along the two cuts in (a). (c) Integrated field for $R_+$ and $U_+$. The circle marks the zero of $I(y)$ for $R_+$.}
\end{figure}

\begin{figure*}[t]
\includegraphics[width=\textwidth]{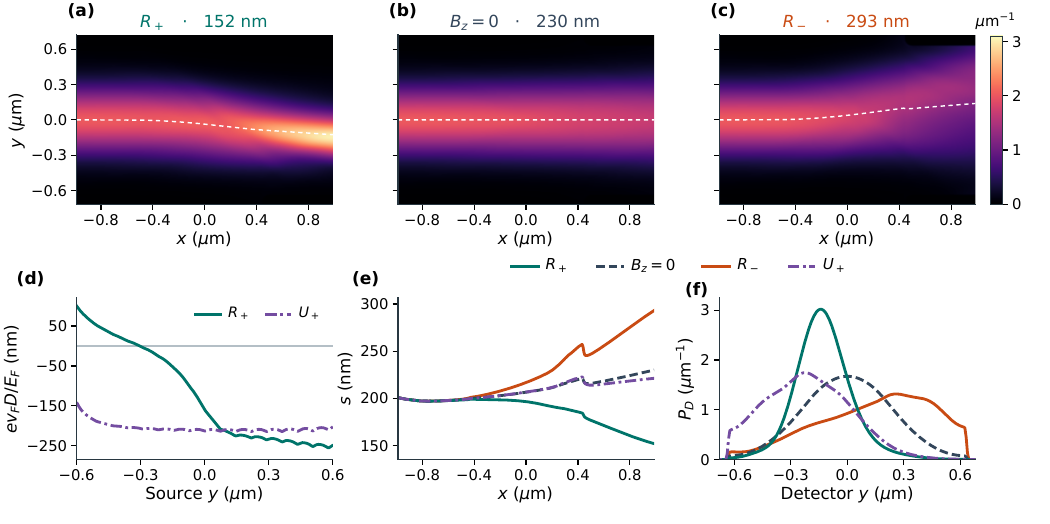}
\caption{\label{f:beam}Propagation at the reference energy $E_0=25$~meV. (a)--(c) Time-integrated density normalized at each $x$. Dashed curves trace the centroids. Labels give rms detector widths. (d) Estimated ray displacement versus the transverse position $y$ at the source. (e) Rms width about each centroid. (f) Normalized detector profiles.}
\end{figure*}

A nonmagnetic spacer of thickness $d=t/2$ separates the film ($t=20$~nm) from the channel at $z=0$. The detector and source lie at $x_D=-x_s=987.3$~nm. The film vertices are $(x_L,\pm h)$ and $(x_D,-h)$, where $x_L=-526.56$~nm and $h=724.02$~nm [Fig.~\ref{f:field}(a)]. We take $\mu_0 M_s=500$~mT, exchange stiffness $A=10$~pJ/m, and zero crystalline anisotropy. We minimize the exchange, demagnetizing, and Zeeman energies\cite{abert} by conjugate gradients in OOMMF 2.1a0.\cite{oommf} All components relax on a mesh with lateral spacing 3.291~nm and vertical spacing 5~nm, both below the exchange length.

Starting from uniform alignment at $H_a=M_s$, we reduce $\mu_0 H_a$ stepwise to 0.5~mT and then to zero. At each step we relax the preceding state until the maximum transverse effective field falls below 1~A/m. Fields along the hypotenuse toward the upper left and lower right yield $R_+$ and $R_-$, respectively. These local minima are reversed to within $7\times10^{-7}M_s$ in each cell.

In $R_+$ the mean magnetization is $0.895M_s$ at $136.37\degangle$ from $+x$, nearly along the hypotenuse ($136.27\degangle$). Midpoint angles on the upper and lower cuts in Fig.~\ref{f:field}(a) are $115.5\degangle$ and $166.2\degangle$, respectively. We also simulate uniform saturation along the hypotenuse ($U_\pm$). Relaxation reduces the magnetostatic energy from 44.37 to 17.79~aJ at an exchange cost of 1.51~aJ.

We obtain $\bz$ by summing the analytic fields of the six faces of each magnetic cell. Internal faces account for jumps in the normal component of $\mathbf M$. For the upper cut in Fig.~\ref{f:field}(b), the two edge fields are $-16.8$ and $-13.5$~mT. On the lower cut they are $-7.1$ and $+15.3$~mT. On this path the field changes sign near $x=-206$~nm, well before the exit at $x=649$~nm.

For a right-moving electron of charge $-e$, the Lorentz force gives $dp_y=eB_z\,dx$. At normal incidence with energy $E_F$ relative to the Dirac point, the momentum magnitude $E_F/v_F$ gives the small-angle deflection $\delta\theta\simeq ev_F I(y)/E_F$, where
\begin{equation}
 I(y)=\int_{x_s}^{x_D} B_z(x,y,0)\,dx .
 \label{eq:I}
\end{equation}
For $R_+$, the upper and lower cuts give $-4.43$ and $+3.10$~T\,nm, respectively [Fig.~\ref{f:field}(c)]. Both integrals are negative for $U_+$.

Define $P_j(y,z)=\int M_j(x,y,z)\,dx$ with $\mathbf M=0$ outside the film. Integrating the dipole field over all $x$ eliminates the odd kernel multiplying $M_x$ and gives
\begin{equation}
 I_\infty(y)=\frac{\mu_0}{2}\partial_y
 \int_{d}^{d+t}\!\left[K_z*P_y+L_z*P_z\right](y)\,dz ,
 \label{eq:proj}
\end{equation}
where the convolution is over $y$. The kernels are $K_z(u)=z/[\pi(u^2+z^2)]$ and $L_z(u)=u/[\pi(u^2+z^2)]$. For an in-plane uniform magnet, $P_y$ follows the local width of the triangle, which decreases linearly away from the base. In $R_+$, rotation toward the base suppresses $M_y$ in the widest part. Consequently, $\int P_y\,dz$ peaks inside the triangle, near $y=-146$~nm. Its smoothed derivative changes sign. Equation~(\ref{eq:proj}) gives a zero at $-147.6$~nm, close to $-148.1$~nm for the finite path.

With $B_z$ evaluated for the positive preparation, integration of the slope gives the paraxial estimate
\begin{align}
 D(y)&=\int_{x_s}^{x_D}(x_D-x)B_z(x,y,0)\,dx ,\nonumber\\
 y_D^{(\pm)}&\simeq y\pm (ev_F/E_F)D(y) .
 \label{eq:D}
\end{align}
At $E_0$, the predicted shifts for the upper and lower rays in $R_+$ [Fig.~\ref{f:beam}(d)] are $-238$ and $+23$~nm, respectively. The lower ray shifts only slightly despite its positive net impulse because $D$ weights the earlier downward deflection more heavily.

For parallel incident rays, let $s_\pm$ denote the rms widths about the respective outgoing centroids. Subtracting the variances in Eq.~(\ref{eq:D}) cancels the incident variance and the term quadratic in $D$, giving
\begin{equation}
 \mathcal C(E_F)\equiv \frac{E_F}{4}(s_-^2-s_+^2)
 \simeq -ev_F\,\mathrm{Cov}_{0}[y,D(y)] .
 \label{eq:C}
\end{equation}
The average uses the incident transverse distribution. For the rectangular barrier model of Refs.~\onlinecite{siu17} and \onlinecite{sr19}, $B_z$ is independent of $y$, so $D$ is constant and the covariance vanishes. A shift decreasing with $y$ gives $\mathcal C>0$. This estimate neglects diffraction, path curvature in sampling the field, and wall reflections.

We test Eq.~(\ref{eq:C}) by propagating wave packets in two equally populated valleys $\xi=\pm1$ under
\begin{equation}
 H_\xi=v_F(\tau_x\pi_x+\xi\tau_y\pi_y)+\Delta(\mathbf r)\tau_z .
\end{equation}
Here $\tau_i$ are Pauli matrices, $\bm{\pi}=-i\hbar\nabla+e\mathbf A$, and $v_F=10^6$~m/s. We set $A_x=0$ and $A_y(x,y)=\int_{x_s}^{x} B_z(x',y,0)\,dx'$. No gate potential or external field is present during propagation. Using $a=6.582$~nm as the length unit, we set the channel width to $208a$. At each wall, $\Delta$ rises from zero to 0.5~eV over $10a$. Opposing side arms span $|x|<x_D/2$. All four leads terminate in absorbers.

We launch the $+x$ eigenspinor $(1,1)^{\mathrm T}/\sqrt{2}$ with envelope
\begin{equation}
 \psi_0\propto\exp\!\left[ik_0 x-\frac{(x-x_s)^2}{4\sigma_x^2}
 -\frac{y^2}{4\sigma_y^2}\right] .
\end{equation}
The initial rms widths satisfy $\sigma_y=2\sigma_x=197.46$~nm. We vary $k_0$ to set the central energy $E_F=\hbar v_F k_0$. The $480\times288$ Fourier grid has square cells and spans $2x_D$ transversely. We propagate by Chebyshev expansion\cite{tal} in 13.16~fs steps. At each $x$, we integrate the valley-summed density over $|t'-(x-x_s)/v_F|\leq395$~fs for $t'>0$. Normalizing over $y$ gives $P_x(y)$ and the variance $s^2(x)=\langle y^2\rangle_x-\langle y\rangle_x^2$.

\begin{figure}[t]
\includegraphics[width=\columnwidth]{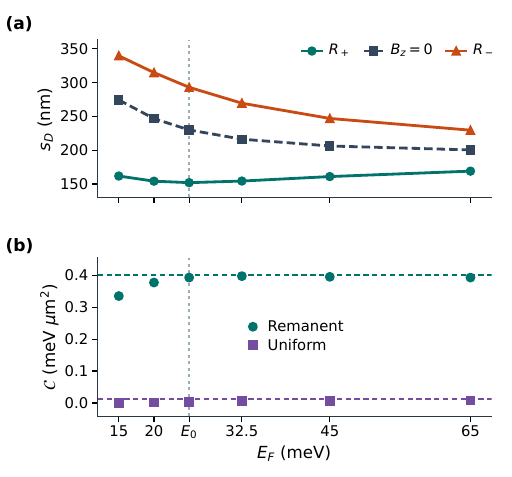}
\caption{\label{f:energy}(a) Detector widths $s_D=s(x_D)$ for fixed incident widths. The dotted line marks $E_0$ from Fig.~\ref{f:beam}. (b) Scaled variance difference from wave packets (symbols) and Eq.~(\ref{eq:C}) without fitted parameters (horizontal lines).}
\end{figure}

At $E_0$, the beam narrows about $y=-126$~nm in $R_+$ and broadens about $y=+140$~nm in $R_-$ relative to the field-free beam [Fig.~\ref{f:beam}(a)--(c)]. The time-integrated longitudinal fluxes are 0.994 and 0.982 for unit incident probability. Current weighting changes each width by less than 1.3~nm. For $U_\pm$, the centroids are 411~nm apart, yet the widths are nearly equal (221 and 223~nm).

We next launch narrower packets ($\sigma_y=\sigma_x$) along the cuts in Fig.~\ref{f:field}(b). For the upper beam, $R_+$ rotates the integrated current by $-7.93\degangle$ and shifts the centroid of its longitudinal component by $-207$~nm relative to zero field. The lower beam turns by $+5.03\degangle$ but shifts only $+8.7$~nm.

For the centered beam, the width difference grows from 61 to 141~nm as $E_F$ decreases from its highest value to $E_0$ [Fig.~\ref{f:energy}(a)]. With the incident Gaussian restricted to the channel, Eq.~(\ref{eq:C}) predicts $\mathcal C=0.400$~meV\,\um$^2$ for $R_\pm$ and $0.011$~meV\,\um$^2$ for $U_\pm$. For $E_F\geq E_0$, the remanent pair gives $0.392$--$0.397$~meV\,\um$^2$ [Fig.~\ref{f:energy}(b)]. As $E_F$ decreases, the orbital deflection increases and the angular spread $\sigma_\theta\simeq 1/(2k_0\sigma_y)$ grows from $1.47\degangle$ to $6.37\degangle$ across the scan. At the lowest energy, $\mathcal C$ falls to $0.335$~meV\,\um$^2$ and the direct flux in $R_-$ drops to 0.898.

At $E_0$, doubling both transport grid dimensions changes either remanent width by less than 0.02~nm. Doubling the lateral magnetic cell size changes each by less than 0.2~nm. On this coarser mesh, rounding the corners to a 50~nm radius reduces the $R_+$ width by 0.15~nm. Doubling the channel width and transverse simulation span gives 157, 240, and 321~nm for $R_+$, zero field, and $R_-$, respectively. Narrowing and broadening persist, but $\mathcal C$ increases to $0.491$~meV\,\um$^2$. Agreement with the ray estimate thus depends on confinement.

In conclusion, reversing the remanent magnetization of a triangular film switches a Dirac beam between narrowing and broadening. A spatially resolved detector could distinguish this effect from a change in the mean trajectory. Our results describe a prepared ballistic beam. Predicting conductance requires a reservoir injection model. A specific device would also require measured film parameters and an assessment of disorder, proximity exchange, and thermal stability.

\par\smallskip
\noindent\textit{Conflict of interest.} The author has no conflicts to disclose.

\par\smallskip
\noindent\textit{Data availability.} Simulation inputs, field maps, and profiles are available from the author upon reasonable request.

\makeatletter
\let\auto@bib@innerbib\@empty
\makeatother


\begin{thebibliography}{10}
\bibitem{siu17} C. Yesilyurt, Z. B. Siu, S. G. Tan, G. Liang, and M. B. A. Jalil, \href{https://doi.org/10.1063/1.4989993}{J. Appl. Phys. \textbf{121}, 244303 (2017)}.
\bibitem{sr19} C. Yesilyurt, Z. B. Siu, S. G. Tan, G. Liang, S. A. Yang, and M. B. A. Jalil, \href{https://doi.org/10.1038/s41598-019-40947-2}{Sci. Rep. \textbf{9}, 4480 (2019)}.
\bibitem{apex15} C. Yesilyurt, S. G. Tan, G. Liang, and M. B. A. Jalil, \href{https://doi.org/10.7567/APEX.8.105201}{Appl. Phys. Express \textbf{8}, 105201 (2015)}.
\bibitem{sood14} B. Soodchomshom, \href{https://doi.org/10.1063/1.4861644}{J. Appl. Phys. \textbf{115}, 023706 (2014)}.
\bibitem{fujita10} T. Fujita, M. B. A. Jalil, and S. G. Tan, \href{https://doi.org/10.1063/1.3473725}{Appl. Phys. Lett. \textbf{97}, 043508 (2010)}.
\bibitem{adv16} C. Yesilyurt, S. G. Tan, G. Liang, and M. B. A. Jalil, \href{https://doi.org/10.1063/1.4943237}{AIP Adv. \textbf{6}, 056303 (2016)}.
\bibitem{bala13} S. Bala Kumar, M. B. A. Jalil, and S. G. Tan, \href{https://doi.org/10.1063/1.4819799}{J. Appl. Phys. \textbf{114}, 084314 (2013)}.
\bibitem{sr16} C. Yesilyurt, S. G. Tan, G. Liang, and M. B. A. Jalil, \href{https://doi.org/10.1038/srep38862}{Sci. Rep. \textbf{6}, 38862 (2016)}.
\bibitem{xu18} Z. Xu, Z. Siu, M. B. A. Jalil, C. Yesilyurt, W. Lv, J. Huang, Y. Zhong, and Y. Chen, \href{https://doi.org/10.1063/1.5035304}{J. Appl. Phys. \textbf{124}, 064301 (2018)}.
\bibitem{ghosh} S. Ghosh and M. Sharma, \href{https://doi.org/10.1088/0953-8984/21/29/292204}{J. Phys.: Condens. Matter \textbf{21}, 292204 (2009)}.
\bibitem{cerchez} M. Cerchez, T. Chirila, H. Bettermann, B. Sch\"uler, and T. Heinzel, \href{https://doi.org/10.1103/PhysRevB.99.085303}{Phys. Rev. B \textbf{99}, 085303 (2019)}.
\bibitem{tay} T. Taychatanapat, K. Watanabe, T. Taniguchi, and P. Jarillo-Herrero, \href{https://doi.org/10.1038/nphys2549}{Nat. Phys. \textbf{9}, 225 (2013)}.
\bibitem{liu} M.-H. Liu, C. Gorini, and K. Richter, \href{https://doi.org/10.1103/PhysRevLett.118.066801}{Phys. Rev. Lett. \textbf{118}, 066801 (2017)}.
\bibitem{apl17} C. Yesilyurt, Z. B. Siu, S. G. Tan, G. Liang, S. A. Yang, and M. B. A. Jalil, \href{https://doi.org/10.1063/1.4997296}{Appl. Phys. Lett. \textbf{111}, 063101 (2017)}.
\bibitem{can} C. Yesilyurt, \href{https://doi.org/10.1063/5.0355786}{J. Appl. Phys. \textbf{140}, 164301 (2026)}.
\bibitem{lara} A. Lara, V. Metlushko, and F. G. Aliev, \href{https://doi.org/10.1063/1.4839315}{J. Appl. Phys. \textbf{114}, 213905 (2013)}.
\bibitem{abert} C. Abert, \href{https://doi.org/10.1140/epjb/e2019-90599-6}{Eur. Phys. J. B \textbf{92}, 120 (2019)}.
\bibitem{oommf} M. J. Donahue and D. G. Porter, \href{https://doi.org/10.6028/NIST.IR.6376}{\textit{OOMMF User's Guide, Version 1.0}}, NISTIR 6376 (National Institute of Standards and Technology, Gaithersburg, MD, 1999).
\bibitem{tal} H. Tal-Ezer and R. Kosloff, \href{https://doi.org/10.1063/1.448136}{J. Chem. Phys. \textbf{81}, 3967 (1984)}.
\end{thebibliography}
\end{document}